\documentclass[11pt]{article}
\usepackage[a4paper,margin=2.4cm]{geometry}
\usepackage{amsmath,amssymb,amsthm,mathtools,bm}
\usepackage{natbib}
\usepackage{hyperref}
\hypersetup{colorlinks=true,linkcolor=blue,citecolor=blue,urlcolor=blue}
\usepackage{booktabs}
\usepackage{enumitem}
\usepackage{ulem}

\renewcommand{\d}{\mathrm{d}}

\title{Dynamical BTZ black holes surrounded by an anisotropic null fluid
}

\author{
Gilberto Aguilar-P\'erez$^{1}$\thanks{gilaguilar@uv.mx},
Cuauhtemoc Campuzano$^{1}$\thanks{ccampuzano@uv.mx},
Miguel Cruz$^{1}$\thanks{miguelcruz02@uv.mx}, J.\ F.\ Saavedra$^{2}$\thanks{joel.saavedra@pucv.cl}\\[4pt]
\normalsize $^{1}$Facultad de F\'isica, Universidad Veracruzana, 91097, Xalapa, Veracruz, M\'exico\\
\normalsize $^{2}$Instituto de F\'isica, Pontificia Universidad Cat\'olica de Valpara\'iso, Casilla 4950, Valpara\'iso, Chile
}
\date{}

\begin{document}
\maketitle

\begin{abstract}
We revisit dynamical BTZ black holes surrounded by a Type II anisotropic null fluid with tangential equation of state $p_{\perp}=w\rho$. The solutions recover the three--dimensional Husain family and its static Kiselev--type counterpart. We complete the usual power--law parametrization by identifying a logarithmic branch at the resonant value $w=1$, corresponding to the charged--BTZ--type geometry, while $w=-1$ renormalizes the effective AdS curvature scale. We establish the energy conditions, curvature properties and trapping--horizon structure, and formulate dynamical horizon thermodynamics within the Kodama--Hayward framework, recovering the Bekenstein--Hawking entropy and distinguishing two quasilocal energy definitions. An exact first law is obtained in the static limit, where the matter parameter is interpreted as anisotropic hair. In the extended phase space, we derive the Joule--Thomson inversion law $T_i\propto P_i^{w/(1+w)}$ and establish an exact criterion relating the sign of the tangential pressure to the existence of maxima or minima along isenthalpic curves, with $w=0$ representing the marginal case.

\end{abstract}

\section{Introduction}
\label{sec:intro}

The $(2+1)$-dimensional black hole discovered by Ba\~nados, Teitelboim and Zanelli (BTZ) \citep{Banados1992,Banados1993} remains the paradigmatic laboratory for questions that are considerably harder to control in $3+1$ dimensions: the microscopic origin of black-hole entropy, the role of asymptotic AdS$_3$ boundary conditions, and the relation between horizon thermodynamics and the underlying conformal field theory \citep{Carlip1995}. Almost all of this understanding, however, rests on the static or stationary BTZ geometry. A physically complete picture must also address how such a horizon forms and evolves as matter falls across it, which requires exact, non-static solutions together with a notion of horizon and temperature that does not presuppose a timelike Killing vector.

Exact solutions for null-fluid collapse in $3+1$ dimensions were given by Husain \citep{Husain1996a} (see also Ref. \citep{Husain1996b} for the scalar-field case). The three-dimensional, asymptotically AdS analog is a family of dynamical, circularly symmetric black holes sourced by a null fluid obeying a linear tangential equation of state $P=k\rho$, constructed in Ref. \citep{Husain1995}. On the thermodynamic side, the appropriate formalism for horizons that are not Killing horizons is the trapping-horizon framework of Hayward \citep{Hayward1994a,Hayward1994b}, combined with the Kodama vector \citep{Kodama1980} and the Misner-Sharp quasilocal energy \citep{MisnerSharp1964}; these ingredients are brought together in the Unified First Law of black-hole dynamics \citep{Hayward1998} and in the associated dynamical (Kodama-Hayward) temperature \citep{Hayward2009}, which reduces to the ordinary Hawking temperature in the stationary limit but is well defined for genuinely time-dependent horizons, in the same spirit as the energy-balance laws for dynamical horizons of Ashtekar and Krishnan \citep{AshtekarKrishnan2002,AshtekarKrishnan2003}. In the static limit, the same geometry has also appeared as a BTZ black hole surrounded by a quintessence-like anisotropic fluid of Kiselev type \citep{Kiselev2003,deOliveira2018}, whose static thermodynamics has been analyzed in massive gravity \citep{CuiXu2021} and, together with a cloud of strings and an electric charge, in a finite cavity \citep{Rbah2026}. To our knowledge, these works do not consider the radiating (Type~II) sector, the trapping-horizon thermodynamics or the Joule-Thomson expansion of the family.

Two issues in this otherwise well-developed setting motivate the
present work. First, although Husain's three-dimensional solution \citep{Husain1995} already describes a null fluid obeying the linear tangential equation of state $P=k\rho$, its standard power-law parametrization does not provide the general solution at the resonant value $k=1$ \citep{Martinez2000,Kamata1995,Clement1996}.
At this value, the two radial modes coalesce and the missing
independent solution is logarithmic, establishing a direct
connection with the charged BTZ geometry. Second the energy
conditions, curvature regularity, trapping-horizon classification,
and Kodama-Hayward thermodynamics of this complete family have not been developed in a unified framework. While the Kodama-Hayward temperature and the Unified First Law are known in general spherical symmetry, their explicit three-dimensional realization  has not been worked out in closed form for an arbitrary anisotropy index.

The paper is organized as follows: Sec.~\ref{sec:field-eqs} sets up the matter model and derives the exact solution; Sec.~\ref{sec:branches} analyzes the branch structure and the two exceptional values of $w$; Sec.~\ref{sec:husain} establishes the correspondence with the Husain family and with three-dimensional Kiselev black holes; Sec.~\ref{sec:energy} discusses energy conditions, curvature regularity and horizon admissibility; Sec.~\ref{sec:horizons} develops the causal structure and horizon classification; Sec.~\ref{sec:thermo} constructs the Kodama-Hayward thermodynamics; Sec.~\ref{sec:JT} extends the static first law to the extended phase space and analyzes the Joule-Thomson expansion; Sec.~\ref{sec:conclusions} summarizes the results and outlines future work.

Throughout we use signature $(-,+,+)$, units with $c=1$, and $\kappa\equiv8\pi G_3$ for the $(2+1)$-dimensional gravitational coupling.

\section{(2+1) Type~II anisotropic null fluid}
\label{sec:field-eqs}

We consider the circularly symmetric metric in ingoing Eddington-Finkelstein coordinates, 
\begin{equation}
\d s^2=-F(v,r)\,\d v^2+2\,\d v\,\d r+r^2\,\d\varphi^2.
\label{eq:metric}
\end{equation}
Under circular symmetry, and in the absence of angular energy flux, the stress tensor can have no mixed components along the angular direction. Moreover, for the metric ansatz considered here, the condition $G_{rr}=0$ implies $T_{\mu\nu}k^\mu k^\nu = 0$ for $k=\partial_r$, which eliminates the $n_\mu n_\nu$ component. The most general compatible stress tensor is therefore characterized by three independent functions: the null flux $\mu$, the energy density $\rho$, and the tangential pressure $p_\perp$. In terms of the null vectors\footnote{Future-pointing null vectors
\[
\ell_\mu=-\delta^v_\mu,\qquad n_\mu=-\tfrac12F\,\delta^v_\mu+\delta^r_\mu,\qquad \ell^\mu\ell_\mu=n^\mu n_\mu=0,\quad \ell^\mu n_\mu=-1.
\] 
With indices raised, $\ell^\mu\partial_\mu=-\partial_r$ is the ingoing null direction and $n^\mu\partial_\mu=\partial_v+\tfrac12F\partial_r$ the outgoing one.}
\begin{equation}
T_{\mu\nu}=\mu\,\ell_\mu\ell_\nu+(\rho+p_\perp)(\ell_\mu n_\nu+\ell_\nu n_\mu)+p_\perp g_{\mu\nu}.
\label{eq:Tmunu}
\end{equation}
When $\mu\neq 0$, $\ell^\mu$ is the only null eigenvector of $T^\mu{}_\nu$, with eigenvalue $-\rho$. The tensor is then non-diagonalizable and belongs to Hawking–Ellis Type II \cite{HawkingEllis}. When $\mu=0$, as in the static limit, it reduces to a Type I anisotropic fluid with energy density $\rho$, tangential pressure $p_\perp$, and effective radial pressure $p_r=-\rho$.

The main goal of the present work is the study of the Einstein equations coupled to the energy-momentum tensor \eqref{eq:Tmunu} 
\begin{equation}
G_{\mu\nu}+\Lambda g_{\mu\nu}=\kappa T_{\mu\nu},\qquad \Lambda=-\frac{1}{\ell^2}<0,
\label{eq:einstein}
\end{equation}
where $\ell$ is the AdS radius. For the metric \eqref{eq:metric}, the nontrivial components of the Einstein equations are, 
\begin{align}
&\frac{1}{2r}\Big[\dot F+FF'\Big]+(\kappa\rho+\Lambda)F+\kappa\mu=0, \label{eq:Gvv}\\
&\frac{F'}{2r}+\Lambda+\kappa\rho=0, \label{eq:Gvr}\\
&\frac12F''+\Lambda-\kappa p_\perp=0, \label{eq:Gphiphi}\\
&\kappa\mu=-\frac{\dot F}{2r}, \label{eq:flux}
\end{align}
where a prime denotes $\partial_r$ and a dot $\partial_v$. Equation \eqref{eq:Gvv} is not independent: by Eq. \eqref{eq:Gvr} it reduces to Eq. \eqref{eq:flux}. Moreover, for this Ansatz $G^v{}_v=G^r{}_r=F'/(2r)$ identically, so the field equations require the mixed-component relation $T^v{}_v=T^r{}_r$, i.e.,
\begin{equation}
p_r=-\rho.
\label{eq:pr}
\end{equation}
Equation~\eqref{eq:pr} is an algebraic consequence of the Type II
decomposition: in mixed form, the stress tensor satisfies
$T^v{}_v=T^r{}_r=-\rho$, corresponding to the effective radial
relation $p_r=-\rho$. It should not be confused with a differential conservation equation.

The geometry~\eqref{eq:metric} therefore admits one free constitutive relation, the tangential equation of state
\begin{equation}
p_\perp=w\rho,
\label{eq:EoS}
\end{equation}
and combining \eqref{eq:Gvr}-\eqref{eq:Gphiphi} with \eqref{eq:EoS} yields a linear ODE for $F$,
\begin{equation}
F''+\frac{w}{r}F'=\frac{2(1+w)}{\ell^2}.
\label{eq:master}
\end{equation}
With the integrating factor $r^w$, one finds for $w\neq1$,
\begin{equation}
F(v,r)=\frac{r^2}{\ell^2}-M(v)-Q(v)\,r^{1-w}
\label{eq:Fsol}
\end{equation}
with $M(v),Q(v)$ arbitrary (the $v$-dependence being admissible because $v$ enters~\eqref{eq:master} only parametrically). 
For the generic family $-1\leq w<1$, positivity of the energy
density requires $Q(v)\geq0$, while the dominant energy condition
restricts the equation-of-state parameter to $|w|\leq1$. Positivity
of the ingoing null flux is a local condition,
\begin{equation}
\mu(v,r)\geq0
\quad\Longleftrightarrow\quad
\dot M(v)+\dot Q(v)r^{1-w}\geq0.
\end{equation}
Thus, the local admissibility conditions for the generic branch are
\begin{equation}
-1\leq w<1,
\qquad
Q(v)\geq0,
\qquad
\dot M(v)+\dot Q(v)r^{1-w}\geq0.
\end{equation}
No separate condition on $\dot M$ follows unless flux positivity is
required over a specified radial domain. If the condition is imposed
throughout the exterior $r\geq r_H(v)$, asymptotic positivity requires
$\dot Q(v)\geq0$, and the remaining inequality needs only to be
checked at the horizon,
\begin{equation}
\dot M(v)+\dot Q(v)r_H^{1-w}\geq0.
\end{equation}
The logarithmic branch $w=1$ must be treated separately, for which
the corresponding condition is
\begin{equation}
\dot M(v)
+
\dot Q(v)\ln\left(\frac{r}{r_0}\right)
\geq0.
\end{equation}
Here $r_0$ is an arbitrary
reference scale required to make the logarithm dimensionless. The frame analysis of Sec.~\ref{sec:energy} shows that these are precisely the conditions imposed by the dominant energy condition. The conservation equations provide an independent consistency check
of the radial dependence of the matter variables. In mixed form, the
nonvanishing components of the stress tensor are
\begin{equation}
T^v{}_v=T^r{}_r=-\rho,
\qquad
T^r{}_v=\mu,
\qquad
T^\phi{}_\phi=p_\perp .
\end{equation}
Consequently, the equations $\nabla_\mu T^\mu{}_\nu=0$ reduce to
\begin{equation}
\mu'+\frac{\mu}{r}-\dot{\rho}=0,
\qquad
\rho'+\frac{\rho+p_\perp}{r}=0,\label{eq:conservation}
\end{equation}
while the angular component is identically satisfied by circular
symmetry. Using $p_\perp=w\rho$, the radial conservation equation
integrates to
\begin{equation}
\rho(v,r)=C(v)r^{-(1+w)}.
\end{equation}
Comparison with the Einstein equations identifies
\begin{equation}
C(v)=\frac{Q(v)(1-w)}{2\kappa}.
\end{equation}
The remaining conservation equation can be written as
\begin{equation}
\frac{\partial}{\partial r}\bigl(r\mu\bigr)
=
r\dot{\rho}.
\end{equation}
For $w\neq1$, its general solution is
\begin{equation}
\mu(v,r)
=
\frac{D(v)}{r}
+
\frac{\dot C(v)}{1-w}r^{-w}.
\end{equation}
With $D(v)=\dot M(v)/(2\kappa)$ and the above identification of
$C(v)$, this becomes
\begin{equation}
\kappa\mu
=
\frac{1}{2r}
\left[
\dot M+\dot Qr^{1-w}
\right],
\end{equation}
in exact agreement with the flux obtained from the Einstein equation
$\kappa\mu=-\dot F/(2r)$ after substituting the metric function
\eqref{eq:Fsol}. Thus, covariant conservation
introduces no additional independent restriction once the Einstein
equations hold, as required by the contracted Bianchi identity, but
it independently confirms the radial scaling of both the density
and the null flux. At the resonant value $w=1$, the same conservation equations give
$\rho=C(v)r^{-2}$ and
\begin{equation}
r\mu=D(v)+\dot C(v)\ln\left(\frac{r}{r_0}\right),
\end{equation}
which reproduces the logarithmic flux of the charged branch after
identifying $C(v)=Q(v)/(2\kappa)$ and
$D(v)=\dot M(v)/(2\kappa)$. Setting $\dot M=\dot Q=0$ gives $\mu=0$,
reducing the source to a static Type~I anisotropic fluid.

\section{Branch structure and special values of $w$}
\label{sec:branches}

Equation \eqref{eq:master} is linear and second order in $r$, with $v$ acting as
a parameter. For $w\neq 1$, its general solution can be written as
Eq.~\eqref{eq:Fsol}, which admits a regular continuation to $w=-1$. Only
$w=1$ is a genuine resonant value of the homogeneous equation:
the two modes $1$ and $r^{1-w}$ coalesce, and the second independent
solution becomes logarithmic. The value $w=-1$ is exceptional for
a different reason. In this case, the source term in Eq.~\eqref{eq:master}
vanishes and the matter contribution $r^{1-w}=r^2$ becomes
degenerate with the AdS curvature term. Thus, $w=-1$ does not
generate a new functional branch, but rather a degeneracy between
the bare cosmological constant and the homogeneous matter density.
Table~1 summarizes the resulting family, including the interior
dust case $w=0$.
\begin{table}[t]
\centering
\begin{tabular}{c c c c}
\hline\hline
$w$ & Hair term in $F$ & $\kappa\rho(r)$ & Interpretation \\
\hline
$-1<w<1$
& $-Qr^{1-w}$
& $\frac{1}{2}Q(1-w)r^{-(1+w)}$
& Anisotropic null-fluid hair
\\
$w=0$
& $-Qr$
& $\frac{Q}{2r}$
& Pressureless tangential sector
\\
$w=1$
& $-Q\ln(r/r_0)$
& $\frac{Q}{2r^2}$
& Resonant charged-BTZ branch
\\
$w=-1$
& $-Qr^2$
& $Q$
& Degenerate with the AdS term
\\
\hline\hline
\end{tabular}
\caption{Branches and special values of the family. The value
$w=1$ is a genuine resonance of the homogeneous equation, whereas
at $w=-1$ the matter contribution becomes degenerate with the AdS
curvature term.}
\label{tab:branches}
\end{table}
At $w=1$, the indicial equation of the homogeneous Euler operator
has a double root, so the second independent solution is
$\ln(r/r_0)$ rather than $r^{1-w}$.  The
general solution is
\begin{equation}
F(v,r)
=
\frac{r^2}{\ell^2}
-M(v)
-Q(v)\ln\left(\frac{r}{r_0}\right),\label{eq:27}
\end{equation}
with matter variables
\begin{equation}
\kappa\rho
=
\kappa p_\perp
=
\frac{Q(v)}{2r^2},
\qquad
p_r=-\rho,
\qquad
\kappa\mu
=
\frac{1}{2r}
\left[
\dot M
+
\dot Q\ln\left(\frac{r}{r_0}\right)
\right].
\end{equation}
This is a genuine $p_\perp=\rho$ null fluid, rather than the
vacuum solution obtained by directly substituting $w=1$ into the
generic expression at fixed $M$ and $Q$. Its stress tensor has the
same algebraic structure as that of a Maxwell field in $2+1$
dimensions, whose electrostatic potential is logarithmic. The
static limit therefore coincides functionally with the charged BTZ
black hole, with the normalization of $Q$ determined by the Maxwell
conventions \citep{Martinez2000,Cadoni2009}. For $\dot Q\neq0$, a Maxwell realization would in addition require a charged null current; within the present effective description, $Q(v)$ is simply the hair function of the $p_\perp=\rho$ fluid. The logarithmic solution can also be understood as a renormalized confluent limit of the generic family. Indeed, setting
$\varepsilon=1-w$ gives
\begin{equation}
\left(\frac{r}{r_0}\right)^{1-w}
=
\left(\frac{r}{r_0}\right)^{\varepsilon}
=
1+\varepsilon\ln\left(\frac{r}{r_0}\right)
+O(\varepsilon^2).
\end{equation}
If the generic hair parameter is rescaled as $Q_{\mathrm{gen}}\,r_0^{1-w}=Q/\varepsilon$, the divergent constant contribution
can be absorbed into a redefinition of $M$, $M=M_{\mathrm{gen}}+Q/\varepsilon$, leaving the finite
logarithmic term. Thus, the charged branch is not obtained by naive
substitution at fixed parameters, but it is recovered through the confluent limit.
At the other endpoint, $w=-1$, Eq.~\eqref{eq:master} becomes
\begin{equation}
F''-\frac{1}{r}F'=0,
\end{equation}
whose general solution is
\begin{equation}
F(v,r)=A(v)r^2-M(v).
\end{equation}
This solution is already contained in the generic expression,
because setting $w=-1$ in Eq.~\eqref{eq:Fsol} gives
\begin{equation}
F(v,r)
=
\left[
\frac{1}{\ell^2}-Q(v)
\right]r^2-M(v)
=
\frac{r^2}{\ell_{\mathrm{eff}}^2(v)}-M(v),
\end{equation}
where
\begin{equation}
\frac{1}{\ell_{\mathrm{eff}}^2(v)}
=
\frac{1}{\ell^2}-Q(v)
=
\frac{1}{\ell^2}-\kappa\rho(v).
\end{equation}
The corresponding matter variables are
\begin{equation}
\kappa\rho=Q(v),
\qquad
p_r=p_\perp=-\rho,
\qquad
\kappa\mu
=
\frac{\dot M+\dot Qr^2}{2r}.
\end{equation}
Therefore, $w=-1$ is not a resonant branch analogous to $w=1$.
Instead, the matter term has the same radial dependence as the AdS
curvature term, so the separation between the bare cosmological
constant and the homogeneous energy density becomes degenerate.
For constant $Q$, the solution is exactly a BTZ geometry with a
renormalized AdS radius (provided $Q<\ell^{-2}$; see Sec.~\ref{sec:energy}). If $Q$ depends on $v$, the time-dependent
vacuum-like sector is accompanied by the null flux required by
energy-momentum conservation.
For completeness, the interior value $w=0$ describes a vanishing
tangential pressure,
\begin{equation}
F(v,r)
=
\frac{r^2}{\ell^2}
-M(v)
-Q(v)r,
\qquad
\kappa\rho
=
\frac{Q(v)}{2r},
\qquad
p_\perp=0,
\qquad
p_r=-\rho.
\end{equation}
Since $p_\perp=0$ and $p_r=-\rho\propto r^{-1}$, this is the three-dimensional counterpart of Letelier's cloud of strings \citep{Letelier1979}, and the linear term $-Qr$ is the string-cloud term of Ref.~\citep{Rbah2026}. This case is regular as a solution of the radial differential
equation and lies strictly inside the dominant-energy interval.
Nevertheless, for $Q\neq0$ its density diverges at the origin, and
the associated curvature invariants show that $r=0$ is a genuine
curvature singularity. In the static limit, the quadratic horizon
equation can admit a single positive root ($M\geq0$), two positive roots, a degenerate (extremal) root, or no positive root ($M<0$), as discussed in Sec.~\ref{sec:horizons}.

\section{Correspondence with the Husain family}
\label{sec:husain}

The generic solution obtained above is not a new family independent of Husain's construction. Rather, for $w\neq1$ it is equivalent to the three-dimensional Husain solution after an explicit redefinition of the arbitrary functions and gravitational
coupling. Here we establish the exact dictionary between the two parametrizations and show that, at the resonant value $k=1$, the usual power-law form of
the Husain solution must be supplemented by an independent logarithmic
branch.
Husain's three-dimensional null-fluid solutions \citep{Husain1995} use the same ingoing ansatz,
\begin{equation}
\d s^2=-F_H\,\d v^2+2\,\d v\,\d r+r^2\,\d\theta^2,\qquad F_H=1-\frac{2m(r,v)}{r},
\end{equation}
with field equations $G_{ab}+\Lambda g_{ab}=2\pi T_{ab}$ and tangential equation of state $P\equiv T^\theta{}_\theta=k\rho$, $k\le1$. Solving the resulting mass equation
\begin{equation}
r^2m''-r(2-k)m'+(2-k)m=\Lambda(1+k)r^3
\label{eq:husain-mass}
\end{equation}
for $k\neq1$ gives
\begin{equation}
m(r,v)=g(v)r+h(v)r^{2-k}+\tfrac12\Lambda r^3,\qquad F_H=1-2g-2h\,r^{1-k}-\Lambda r^2,
\end{equation}
\begin{equation}
\rho_H=\frac{h(1-k)}{2\pi}r^{-(1+k)},\qquad P_H=k\rho_H.
\end{equation}

Then comparing $F=-\Lambda r^2-M-Qr^{1-w}$ with $F_H=-\Lambda r^2+(1-2g)-2h\,r^{1-k}$ term by term gives the exact map
\begin{equation}
w=k,\qquad Q(v)=2h(v),\qquad M(v)=2g(v)-1,\qquad \kappa=8\pi G_3\ \longleftrightarrow\ 2\pi\ \ (G_3=\tfrac14).
\label{eq:dictionary}
\end{equation}
Hence the generic power-law sector of our solution is physically
equivalent to Husain's family. The additional content arises at
$k=1$, where the assumed power-law basis becomes degenerate and
must be replaced by the logarithmic second solution. The additive $+1$ in $F_H$ is the AdS ground-state energy: $g=0$ gives $M=-1$ (global AdS$_3$ vacuum), while $g=\tfrac12$ gives $M=0$ (massless BTZ); the BTZ convention absorbs this constant so that the black-hole branch is $M>0$. Under~\eqref{eq:dictionary}, the density, tangential pressure, radiative flux, and mass function of~\eqref{eq:Fsol} coincide identically with Husain's $\rho_H,P_H,m$, and the energy-condition bands map consistently: $h(v)\ge0,\ \dot m>0$ correspond to our $Q(v)\ge0,\ \dot M+\dot Q\,r^{1-w}\ge0$, while $k\le1$ is our $w\le1$. Husain imposes the dominant energy condition in the form $P\ge0$, $\rho\ge P$ \citep{Husain1995}, which restricts the band to $0\le k\le1$. The frame analysis of Sec.~\ref{sec:energy} shows that, for this Type~II source, the DEC only requires $|p_\perp|\le\rho$, so that the negative-pressure interval $-1\le w<0$ is also admissible. Husain observes that at $k=1$ the function $h$ drops out of the stress-energy tensor, setting $k=1$ being equivalent to setting $h=0$, so that $P=\rho=0$ and one recovers the null-dust (Vaidya-BTZ) metric \citep{Husain1995}. This statement is exact within the parametrization $m=gr+hr^{2-k}+\tfrac12\Lambda r^3$, but that ansatz is not the general solution of~\eqref{eq:husain-mass} at $k=1$: the indicial equation $(s-1)^2=0$ has a double root $s=1$, so the second homogeneous solution is $r\ln r$, not $r^{2-k}=r$. The general $k=1$ solution is instead

\begin{equation}
m(r,v)
=
g(v)r
+
h(v)r\ln\left(\frac{r}{r_0}\right)
+
\frac{1}{2}\Lambda r^3.
\label{eq:husain-log}
\end{equation}
A change of the reference scale $r_0$ is absorbed into the
coefficient $g(v)$ and therefore corresponds to a redefinition of
the mass function. The same relations then give $\rho=P=h/(2\pi r^2)\neq0$, which is exactly the logarithmic branch~\eqref{eq:27} under $Q=2h$. Hence a $k=1$ null-fluid black hole is not forced to have $P=\rho=0$: the sourceless statement corresponds to the naive substitution $k=1$ at fixed $(g,h)$ in the generic $r^{2-k}$ branch, whereas the confluent (renormalized) limit of Sec.~\ref{sec:branches} yields the genuinely independent $k=1$ member, the dynamical charged-BTZ-type black hole. This reconciles Husain's own remark that the charged BTZ black hole lies outside his polynomial horizon family, since its electric potential in two spatial dimensions is logarithmic: that charged case is precisely the resonant $k=1$ member restored by~\eqref{eq:husain-log}.

\subsection{Relation to three-dimensional Kiselev black holes}
\label{sec:kiselev}

In the static limit the family also coincides with the three-dimensional analog of Kiselev's black holes surrounded by quintessence \citep{Kiselev2003}. In that description the source is an effective anisotropic fluid with $T^t{}_t=T^r{}_r=-\rho_q$, $\rho_q\propto r^{-2(1+w_q)}$, and tangential component $(1+2w_q)\rho_q$ \citep{deOliveira2018,Rbah2026}. Comparison with Eqs.~\eqref{eq:pr} and~\eqref{eq:EoS} and with the density of Table~\ref{tab:branches} gives the dictionary
\begin{equation}
w=1+2w_q,\qquad \rho\propto r^{-(1+w)}=r^{-2(1+w_q)} .
\label{eq:kiselev}
\end{equation}
The cosmological range $-1<w_q<0$ considered in Ref.~\citep{deOliveira2018} is mapped onto the open dominant-energy band $-1<w<1$; the cloud of strings value $w_q=-1/2$ corresponds to the dust branch $w=0$, and the negative-pressure interval $-1<w<0$ corresponds to $-1<w_q<-1/2$. The solution of Ref.~\citep{deOliveira2018}, $F=r^2/\ell^2-Q\,r^{1-w}$ in planar coordinates, is the member $M=0$ of Eq.~\eqref{eq:Fsol}, whereas Ref.~\citep{Rbah2026} combines the general power-law term with a string cloud and a logarithmic Maxwell term, i.e., with the $w=0$ and $w=1$ structures of Table~\ref{tab:branches}. The limit $w_q\to0$, in which the Kiselev term reduces to a shift of the BTZ mass \citep{deOliveira2018}, is precisely the naive substitution $w=1$ discussed above; the independent logarithmic member is not obtained in that limit. Static thermodynamic properties of these Kiselev-type BTZ black holes have been analyzed in massive gravity \citep{CuiXu2021} and, with additional sources, in a finite cavity \citep{Rbah2026}. The radiating (Type~II) completion with arbitrary $M(v)$ and $Q(v)$, the trapping-horizon and Kodama-Hayward analysis of Secs.~\ref{sec:horizons} and~\ref{sec:thermo}, and the Joule-Thomson analysis of Sec.~\ref{sec:JT} go beyond those works.

\section{Energy conditions, curvature regularity and horizon admissibility}
\label{sec:energy}

A positive root $F(v,r_H)=0$ defines a marginal circular surface and is therefore a candidate trapping horizon. Its local physical admissibility requires that the geometry be regular at the root, that the root be separated from any central curvature singularity, and that the surrounding matter satisfy the chosen energy conditions. These are local and quasilocal requirements. By themselves, they neither establish the existence of a global event horizon nor determine whether the central singularity is
globally visible. We establish these local prerequisites before performing the outer/inner trapping-horizon classification of Sec.~\ref{sec:horizons}.

\subsection{Energy conditions}

In the orthonormal triad $E_{\hat0}=\tfrac{1}{\sqrt2}(\ell+n)$, $E_{\hat1}=\tfrac{1}{\sqrt2}(\ell-n)$, $E_{\hat2}=r^{-1}\partial_\varphi$, the stress tensor~\eqref{eq:Tmunu} takes the frame form
\begin{equation}
T_{\hat a\hat b}=\begin{pmatrix}\rho+\tfrac{\mu}{2} & -\tfrac{\mu}{2} & 0\\ -\tfrac{\mu}{2} & -\rho+\tfrac{\mu}{2} & 0\\ 0&0&p_\perp\end{pmatrix},\qquad \eta_{\hat a\hat b}=\mathrm{diag}(-1,1,1),
\label{eq:frame}
\end{equation}
a non-diagonalizable Jordan cell for $\mu\neq0$ (Hawking-Ellis Type~II). Writing a general future-directed timelike unit vector as $u=a\,\ell+b\,n+c\,E_{\hat2}$, with $a,b>0$ and $2ab=1+c^2$, one finds
\begin{equation}
T_{\mu\nu}u^\mu u^\nu=b^2\mu+\rho+c^2(\rho+p_\perp).
\label{eq:Tuu}
\end{equation}
Scanning over $b$ and $c$, and requiring for the DEC that $-T^\mu{}_\nu u^\nu$ be future-directed causal, shows that
\begin{align}
\text{NEC}&\iff \mu\ge0,\ \rho+p_\perp\ge0, \label{eq:NEC}\\
\text{WEC}&\iff \mu\ge0,\ \rho\ge0,\ \rho+p_\perp\ge0, \label{eq:WEC}\\
\text{DEC}&\iff \mu\ge0,\ \rho\ge0,\ -\rho\le p_\perp\le\rho, \label{eq:DEC}
\end{align}
where the radial condition $|p_r|=\rho$ is saturated automatically by~\eqref{eq:pr}, so DEC adds only $|p_\perp|\le\rho$ to WEC.
In three spacetime dimensions, the strong energy condition requires
\begin{equation}
\left(
T_{\hat a\hat b}
-
T\eta_{\hat a\hat b}
\right)
u^{\hat a}u^{\hat b}
\geq 0
\label{eq:SEC-definition}
\end{equation}
for every future-directed timelike vector $u^{\hat a}$. Evaluating this condition only on the comoving observer gives
\[
(p_\perp-\rho)+\frac{\mu}{2}\geq0,
\]
but this is only a necessary condition. Performing the contraction with a general future-directed timelike vector and using $T=p_\perp-2\rho$, one obtains $(T_{\mu\nu}-Tg_{\mu\nu})u^\mu u^\nu=b^2\mu+(p_\perp-\rho)+c^2(\rho+p_\perp)$, so that
\begin{equation}
\mathrm{SEC}
\quad\Longleftrightarrow\quad
\mu\geq0,
\qquad
p_\perp-\rho\geq0,
\qquad
p_\perp+\rho\geq0.
\label{eq:SEC-general}
\end{equation}
Equivalently,
\begin{equation}
\mathrm{SEC}
\quad\Longleftrightarrow\quad
\mu\geq0,
\qquad
p_\perp\geq|\rho|.
\label{eq:SEC-compact}
\end{equation}
For $\rho>0$ and $p_\perp=w\rho$, this reduces to $w\geq1$.
Consequently, within the dominant-energy interval $-1\leq w\leq1$,
the SEC is satisfied only at the endpoint $w=1$. A finite ingoing flux cannot restore the full SEC for $w<1$, because observers
boosted towards the ingoing null direction $\ell^\mu$, i.e., moving along with the radiation ($b\to0$), see the flux contribution $b^2\mu$ redshifted away and remain sensitive to the condition $p_\perp-\rho\geq0$ independently of $\mu$.

\begin{table}[h]
\centering
\begin{tabular}{@{}llll@{}}
\toprule
Condition & Inequalities & Band in $(w,Q,\mu)$\\
\midrule
NEC & $\mu\ge0,\ (1+w)\rho\ge0$ & $\mu\ge0,\ w\ge-1$\\
WEC & NEC and $\rho\ge0$ & $\mu\ge0,\ Q\ge0,\ w\ge -1$\\
DEC & WEC and $|p_\perp|\le\rho$ & $\mu\ge0,\ Q\ge0,\ -1\le w\le1$\\
SEC & $\mu\geq0$ and $p_\perp\geq|\rho|$ & $\mu\ge0,\ w\ge1$\\
\bottomrule
\end{tabular}
\caption{Energy conditions for the family~\eqref{eq:Fsol}. Here $\mu\ge0$ means $\dot M+\dot Q\,r^{1-w}\ge0$ (ingoing flux) and $Q\ge0$ follows from $\rho\ge0$ for $w<1$. The bands in the last column assume $\rho>0$; for $w<1$ this means $Q>0$, at $w=1$ one has $\kappa\rho=Q/(2r^2)$, and for $w>1$ it would require $Q<0$.}
\label{tab:energy}
\end{table}
As summarized in Table~\ref{tab:energy}, within the positive-energy sector the DEC selects the interval $-1\leq w\leq1$. We adopt the DEC, which contains the WEC and the NEC and, in particular, the flux condition $\mu\ge0$, as the physical admissibility requirement; on the generic branch it is equivalent to the window~\eqref{eq:window}. The SEC is recorded for completeness but is not imposed, since for $\rho>0$ it is violated for every $w<1$, including the dust branch $w=0$. Within the DEC interval, the SEC is therefore satisfied only by the logarithmic endpoint $w=1$.

\subsection{Curvature invariants and asymptotic structure}

Since the Weyl tensor vanishes identically in three dimensions, the curvature is determined by the Ricci tensor. For the metric~\eqref{eq:metric} the Ricci tensor has only two distinct eigenvalues, so all algebraic curvature invariants are functions of $R$ and $R_{\mu\nu}R^{\mu\nu}$, with the Kretschmann scalar fixed by the identity $K=4R_{\mu\nu}R^{\mu\nu}-R^2$. For a general $F(v,r)$,
\begin{equation}
R=-\Big(F''+\frac{2F'}{r}\Big),\qquad
R_{\mu\nu}R^{\mu\nu}=\frac12\Big(F''+\frac{F'}{r}\Big)^2+\Big(\frac{F'}{r}\Big)^2,
\label{eq:curvature}
\end{equation}
independent of $\dot F$: the radiative sector does not enter the scalar curvature invariants. Writing $\sigma(r)\equiv2\kappa\rho=Q(1-w)r^{-(1+w)}$ and substituting~\eqref{eq:Fsol},
\begin{equation}
R=-\frac{6}{\ell^2}+(2-w)\sigma,\qquad
R_{\mu\nu}R^{\mu\nu}=\frac12\Big(\frac{4}{\ell^2}-(1-w)\sigma\Big)^2+\Big(\frac{2}{\ell^2}-\sigma\Big)^2.
\label{eq:curvature-explicit}
\end{equation}
These expressions also hold at $w=1$, with $\sigma=Q/r^2$.

For the generic branch $-1<w<1$, one has
$\sigma(r)\to0$ as $r\to\infty$, and therefore
\begin{equation}
R\to-\frac{6}{\ell^2},
\qquad
R_{\mu\nu}R^{\mu\nu}\to\frac{12}{\ell^4},
\qquad
K\to\frac{12}{\ell^4}.
\end{equation}
The logarithmic branch $w=1$ has the same asymptotic curvature
limits because its matter density decays as $r^{-2}$. These
solutions are therefore asymptotically locally AdS in the curvature sense. Their metric falloffs are nevertheless weaker than the standard Brown-Henneaux conditions: for $-1<w<1$,
$\delta g_{vv}\sim Qr^{1-w}$, while for $w=1$,
$\delta g_{vv}\sim Q\ln(r/r_0)$. A consistent definition of
asymptotic charges therefore requires relaxed boundary conditions
and, in the logarithmic case, an appropriate renormalization
prescription \textcolor{blue}{\citep{Cadoni2009}}.
The endpoint $w=-1$ must again be treated separately. In this case
the geometry has constant asymptotic curvature determined by
\begin{equation}
\frac{1}{\ell_{\mathrm{eff}}^2}
=
\frac{1}{\ell^2}-Q.
\end{equation}
Within the WEC sector $Q\ge0$, it remains asymptotically AdS only when $0\leq Q<\ell^{-2}$. At $Q=\ell^{-2}$ the quadratic AdS term
vanishes, whereas for $Q>\ell^{-2}$ the effective cosmological
constant changes sign. For $Q\neq0$ and $-1<w<1$, $r=0$ is a genuine scalar-curvature singularity, since $\sigma\propto r^{-(1+w)}\to\infty$ there and $R\sim r^{-(1+w)}, \,R_{\mu\nu}R^{\mu\nu}\sim r^{-2(1+w)}$ diverge (the same holds at $w=1$, where $R\simeq Q/r^2$). The only curvature-regular members are (i) vacuum BTZ, $Q=0$, for which $R=-6/\ell^2$ and $K=12/\ell^4$ are constant, and (ii) the cosmological branch $w=-1$, for which $\sigma=2Q$ is $r$-independent and $R=6(Q-\ell^{-2})$, $K=12(Q\ell^2-1)^2/\ell^4$ are finite everywhere. The dust branch also provides a useful refinement of the regularity discussion in Ref.~\citep{Husain1995}. Although the $k=0$ solution was described there as having no curvature singularity at $r=0$, direct evaluation of the invariants gives
\[
R\sim\frac{2Q}{r},
\qquad
K\sim\frac{2Q^2}{r^2},
\]
as follows from Eq.~\eqref{eq:curvature-explicit}. Both quantities diverge consistently with the behavior $\rho=Q/(2\kappa r)\to\infty$. More generally, within the present family the origin is curvature-singular for $Q\neq0$ and $w>-1$. For the generic hairy branch, $R\sim r^{-(1+w)}$ and $K\sim r^{-2(1+w)}$ (more precisely, $K\simeq(2+w^2)\sigma^2$ as $r\to0$), so the divergence of the curvature invariants is weaker than the leading $r^{-8}$ behavior of the Kretschmann scalar in the four-dimensional Reissner-Nordstr\"om geometry. This local singular behavior does not preclude the existence of two positive roots of the horizon equation. When present, the smaller root is locally classified as a future-inner trapping horizon and the larger one as a future-outer trapping horizon. Whether the inner trapping horizon becomes a Cauchy horizon in the maximal extension remains a global question beyond the scope of the present quasilocal analysis.

\subsection{Horizon admissibility}
\label{sec:energy}

Any simple positive root $r_+>0$ of $F=0$, by contrast, is a coordinate-regular hypersurface: no metric function in~\eqref{eq:metric} contains $F^{-1}$, $\det g=-r^2$ is analytic and nondegenerate, and~\eqref{eq:curvature-explicit} is manifestly finite there. Horizons are therefore never curvature singularities in this family; the singular set is confined to $r=0$.

The previous results provide local criteria for selecting physically admissible horizon candidates. A positive root
$r_H(v)>0$ of
\begin{equation}
F(v,r_H)=0
\end{equation}
is regular whenever the curvature invariants remain finite there.
For the generic hairy family with $Q\neq0$ and $w>-1$, this
requires that the root be separated from the curvature singularity
at $r=0$. We restrict attention to roots embedded in matter
satisfying the dominant energy condition (hence the WEC and the NEC) in the exterior,
\begin{equation}
Q(v)\geq0,
\qquad
-1\leq w<1,
\qquad
\dot M(v)+\dot Q(v)r^{1-w}\geq0,
\end{equation}
with the logarithmic flux condition used separately at $w=1$.
These requirements select regular marginal surface candidates
supported by physically admissible matter. They are local and
quasilocal conditions: by themselves, they do not establish the
existence of a global event horizon or prove cosmic censorship.
The trapping character of each positive root, including its
future-outer, future-inner, or degenerate nature, is determined
from the null expansions in the next section.

\section{Trapping-horizon structure}
\label{sec:horizons}

The future-directed outgoing and ingoing null vectors of~\eqref{eq:metric} are $k_+^\mu=(1,\tfrac12F,0)$, $k_-^\mu=(0,-1,0)$, with $k_+\!\cdot\!k_+=k_-\!\cdot\!k_-=0$, $k_+\!\cdot\!k_-=-1$ (i.e., $k_+=n$ and $k_-=\ell$ in the notation of Sec.~\ref{sec:field-eqs}). The corresponding expansions, $\theta_{(k)}=r^{-1}k^\mu\partial_\mu r$, are
\begin{equation}
\theta_{(+)}=\frac{F}{2r},\qquad \theta_{(-)}=-\frac1r.
\label{eq:expansions}
\end{equation}
The ingoing expansion is negative everywhere: ingoing rays always converge. A circle is trapped ($\theta_{(+)}\theta_{(-)}>0$) iff $F<0$, and untrapped iff $F>0$; a marginally trapped circle occurs where
\begin{equation}
F(v,r_H)=0,\qquad r_H>0.
\label{eq:horizon-loc}
\end{equation}
A smooth family of simple positive roots $r_H(v)$ traces a hypersurface $\mathcal H=\{r=r_H(v)\}$ foliated by marginal circles ($\theta_{(+)}=0$). Since $\theta_{(-)}=-1/r_H<0$ on it, $\mathcal H$ is a future trapping horizon in Hayward's sense \citep{Hayward1994a}. It is outer if $\mathcal{L}_{k_-}\theta_{(+)}<0$ and inner if $\mathcal{L}_{k_-}\theta_{(+)}>0$ on $\mathcal H$; because $\theta_{(+)}=0$ there, this sign is invariant under positive rescalings of the null normals.
The outer/inner dichotomy is decided by $\mathcal{L}_{k_-}\theta_{(+)}|_H=-F'(r_H)/2r_H$, so that
\begin{equation}
\text{future-outer (FOTH)}\iff F'(r_H)>0,\qquad
\text{future-inner (FITH)}\iff F'(r_H)<0,
\label{eq:outerinner}
\end{equation}
degenerate (extremal) iff $F'(r_H)=0$: an outer horizon is one across which $F$ increases outward, as for the BTZ event horizon; an inner horizon is one across which $F$ decreases outward.

The Kodama vector, $K^a=\epsilon^{ab}\nabla_br$, with $\epsilon_{ab}$ the volume form of the normal two-space $x^a=(v,r)$ oriented so that $K$ is future-directed in the untrapped region, is $K=\partial_v$ for the metric~\eqref{eq:metric}. It is divergence-free, $\nabla_\mu K^\mu=0$, and $K^\mu K_\mu=-F$: it is timelike in untrapped regions, null on the trapping horizon and spacelike in trapped regions. It is a Killing vector only in the static case $\dot M=\dot Q=0$, where it reduces to the stationary Killing field; in general it is not tangent to $\mathcal H$. Hayward's trapping-horizon surface gravity is defined on the normal two-space \citep{Hayward1998},
\begin{equation}
\kappa_H=\tfrac12\,h^{ab}D_aD_br\big|_{\mathcal H},
\qquad\text{equivalently}\qquad
K^a\nabla_{[a}K_{b]}=\kappa_H K_b\ \ \text{on }\mathcal H,
\label{eq:kappaH-def}
\end{equation}
where $h_{ab}$ is the metric of the normal space and $D_a$ its Levi-Civita connection. For the metric~\eqref{eq:metric}, $h^{ab}D_aD_br=F'$ identically (the full three-dimensional $\Box r=F'+F/r$ agrees with it only on the horizon), so that
\begin{equation}
\kappa_H=\frac12F'(r_H)=\frac{r_H}{\ell^2}-\frac{Q(1-w)}{2}\,r_H^{-w},
\label{eq:kappaH}
\end{equation}
so that, combining with~\eqref{eq:outerinner},
\begin{equation}
\kappa_H>0\iff\text{FOTH},\qquad \kappa_H<0\iff\text{FITH},\qquad \kappa_H=0\iff\text{extremal}.
\label{eq:kappaH-classification}
\end{equation}
The sign of the surface gravity therefore carries no independent information: it coincides with Hayward's outer/inner classifier and vanishes exactly at the degenerate root. For vacuum BTZ ($Q=0$, $M>0$), $r_H=\ell\sqrt M$ and $\kappa_H=\sqrt M/\ell>0$, the standard result.

Write $f(r)\equiv F(v,r)=r^2/\ell^2-M-Qr^{1-w}$ for fixed $v$ in the band $-1<w<1$, $Q>0$. Then $f$ has a single stationary point,
\begin{equation}
r_c=\Big[\tfrac12Q\ell^2(1-w)\Big]^{1/(1+w)},
\label{eq:rc}
\end{equation}
a global minimum, with $f'<0$ for $r<r_c$, $f'>0$ for $r>r_c$, $f(0^+)=-M$ and $f(\infty)=+\infty$. The horizon inventory then depends only on the signs of $M$ and $f(r_c)$; see Table~\ref{tab:roots}.

\begin{table}[h]
\centering
\begin{tabular}{@{}lll@{}}
\toprule
Regime & \# roots $r_H>0$ & Classification\\
\midrule
$M>0$ & 1 & FOTH, $\kappa_H>0$ (BTZ-like)\\
$M<0,\ f(r_c)<0$ & 2 & FITH$(r_-)$ + FOTH$(r_+)$, $\kappa_H(r_-)<0<\kappa_H(r_+)$\\
$M=M_{\rm ext}<0,\ f(r_c)=0$ & 1 (double) & extremal, $\kappa_H=0$, $r_-=r_+=r_c$\\
$M<0,\ f(r_c)>0$ & 0 & no positive trapping-horizon root\\
$M=0$ & 1 & FOTH, $\kappa_H>0$, $r_H=(Q\ell^2)^{1/(1+w)}$\\
\bottomrule
\end{tabular}
\caption{Classification of the horizons of $F=r^2/\ell^2-M-Qr^{1-w}$ in the band $-1<w<1$, $Q>0$. All horizons are future ($\theta_{(-)}<0$).}
\label{tab:roots}
\end{table}

The degenerate configuration occurs at $r_H=r_c$ with
\begin{equation}
M_{\rm ext}=-\frac{1+w}{1-w}\,\frac{r_c^2}{\ell^2}<0,\qquad Q=\frac{2r_c^{1+w}}{\ell^2(1-w)},
\label{eq:extremal}
\end{equation}
separating the two-root regime
$M_{\mathrm{ext}}<M<0$ from the regime
$M<M_{\mathrm{ext}}$, in which no positive trapping-horizon root exists. For $w=0$ this reduces to the familiar quadratic $r^2/\ell^2-Qr-M=0$, with $r_\pm=\tfrac12\ell^2\big(Q\pm\sqrt{Q^2+4M/\ell^2}\big)$ and $M_{\rm ext}=-Q^2\ell^2/4$, the Reissner-Nordstr\"om-like causal structure already noted by Husain \citep{Husain1995}.

With $M=M(v)$, $Q=Q(v)$, differentiating $F(v,r_H(v))=0$ and using $\dot F=-2r\kappa\mu$, $F'|_H=2\kappa_H$ gives
\begin{equation}
\dot r_H=\frac{r_H\,\kappa\mu(r_H)}{\kappa_H}.
\label{eq:horizon-evolution}
\end{equation}
The vector $\xi=\partial_v+\dot r_H\partial_r$ is tangent to $\mathcal H$, with $\xi\cdot\xi=2\dot r_H$ there. For a future-outer horizon ($\kappa_H>0$) with ingoing flux respecting the NEC ($\mu\ge0$), $\dot r_H\ge0$: the outer horizon is non-shrinking, growing whenever radiation crosses it, in agreement with Hayward's second law \citep{Hayward1994a}; for $\mu(r_H)>0$ it is spacelike, i.e., a dynamical horizon in the sense of Refs.~\citep{AshtekarKrishnan2002,AshtekarKrishnan2003}. For an inner horizon ($\kappa_H<0$) the same flux drives $\dot r_H\le0$, and the inner horizon is timelike. Vanishing flux gives a null (isolated) horizon rather than a spacelike dynamical one.

For the logarithmic branch $w=1$, $\kappa_H=r_H/\ell^2-Q/(2r_H)$, and $f$ has a single minimum at $r_c=\sqrt{Q\ell^2/2}$. Unlike the power-law band, $f(0^+)=+\infty$ for $Q>0$, so the root inventory depends only on the sign of $f(r_c)=Q/2-M-Q\ln(r_c/r_0)$: an inner-outer pair for $f(r_c)<0$, a degenerate horizon for $f(r_c)=0$, and no positive root for $f(r_c)>0$, for either sign of $M$. This is the charged-BTZ Reissner-Nordstr\"om-type structure. Since a shift of $r_0$ is absorbed into $M$, the sign of $M$ alone has no invariant meaning on this branch \citep{Cadoni2009}. For the cosmological branch $w=-1$, $F=r^2/\ell_{\rm eff}^2-M$ has a single future-outer horizon $r_H=\ell_{\rm eff}\sqrt M$ ($M>0$, $Q<\ell^{-2}$) with $\kappa_H=\sqrt M/\ell_{\rm eff}$ and no inner horizon: a BTZ black hole with renormalized AdS radius. Both are consistent with the general classification~\eqref{eq:kappaH-classification}.

\section{Kodama-Hayward thermodynamics}
\label{sec:thermo}

The Kodama-Hayward temperature of a future-outer horizon is $T=\kappa_H/2\pi$ \citep{Hayward1998,Hayward2009}, which from~\eqref{eq:kappaH} reads
\begin{equation}
T=\frac{1}{2\pi}\Big(\frac{r_H}{\ell^2}-\frac{Q(1-w)}{2}r_H^{-w}\Big)
=\frac{1}{4\pi}\Big[\frac{(1+w)r_H}{\ell^2}+\frac{(1-w)M}{r_H}\Big],
\label{eq:temperature}
\end{equation}
the second form following from eliminating $Q$ through the horizon condition. For $Q=0$ this collapses to the BTZ value $T=r_H/2\pi\ell^2$. On a future-inner horizon $\kappa_H<0$ and $T<0$ formally, while $T=0$ exactly at extremality.

Splitting the geometry into the normal two-space $x^a=(v,r)$ and the circular fiber of areal radius $r$ (area $A=2\pi r$, areal volume $V=\pi r^2$), the invariant $\chi\equiv h^{ab}\partial_ar\,\partial_br=F$ defines the Misner-Sharp energy \citep{MisnerSharp1964,Hayward1996}
\begin{equation}
E_{\rm MS}=\frac{1}{8G_3}(1-F)=\frac{1}{8G_3}\Big[1+M-\frac{r^2}{\ell^2}+Qr^{1-w}\Big].
\label{eq:EMS}
\end{equation}
In $D$ dimensions the generalized Misner-Sharp energy is proportional to $r^{D-3}(k-h^{ab}\partial_ar\,\partial_br)$ \citep{MaedaNozawa2008}. For $D=3$ the factor $r^{D-3}$ is unity and the constant $k$ is not fixed by the intrinsic geometry of the circle, so the additive constant in Eq.~\eqref{eq:EMS} is conventional; the choice $k=1$ matches the normalization of Husain's ansatz $F_H=1-2m/r$. Following Hayward \citep{Hayward1998}, the work density and the energy-supply one-form are
\begin{equation}
W=-\tfrac12h^{ab}T_{ab},\qquad \Psi_a=T_a{}^{b}\partial_br+W\partial_ar .
\end{equation}
Using $T_{vv}=\mu+\rho F$, $T_{vr}=-\rho$, $T_{rr}=0$, one finds $W=\rho$ and $\Psi=\mu\,\d v$; physically $W=\tfrac12(\rho-p_r)=\rho$ using~\eqref{eq:pr}, and the supply is purely the ingoing radiation flux. Including the cosmological term as an effective isotropic source, the Unified First Law \citep{Hayward1998}
\begin{equation}
\d E_{\rm MS}=A\,\Psi+\widetilde W\,\d V,\qquad \widetilde W=\rho+\frac{\Lambda}{\kappa}=\rho-\frac{1}{8\pi G_3\ell^2},
\label{eq:unified}
\end{equation}
holds identically, with integrability condition precisely $\nabla_\mu T^\mu{}_v=0$: componentwise, $\partial_vE_{\rm MS}=2\pi r\mu$ and $\partial_rE_{\rm MS}=2\pi r\widetilde W$ both follow by direct differentiation of Eq.~\eqref{eq:EMS}, using Eqs.~\eqref{eq:Gvr} and~\eqref{eq:flux}, and cross-differentiation reproduces the $v$-conservation law $\dot\rho=\mu'+\mu/r$ of Sec.~\ref{sec:field-eqs}.

A structural feature of $2+1$ dimensions follows directly from Eq.~\eqref{eq:Gvr}, which can be written as $\tfrac12F'=-\kappa\,r\,\widetilde W$ for all $(v,r)$. Evaluated on the trapping horizon,
\begin{equation}
\kappa_H=-\kappa\,r_H\,\widetilde W\big|_{\mathcal H}=-8\pi G_3\,r_H\,\widetilde W\big|_{\mathcal H},
\label{eq:kappa-W}
\end{equation}
so the surface gravity is fixed entirely by the local effective work density. In four dimensions $\kappa_H$ also contains a contribution from the Misner-Sharp energy \citep{Hayward1998}; in $D$ dimensions this contribution is weighted by the factor $r^{D-3}$ that becomes trivial for $D=3$, which is the origin of the degeneracy found below. Let
\begin{equation}
\xi
=
\partial_v+\dot r_H\partial_r
\end{equation}
be tangent to the trapping horizon. For a nonextremal
future-outer horizon, the Clausius statement identifies the projected
energy supply with the entropy flux,
\begin{equation}
A\langle\Psi,\xi\rangle
=
T\langle dS,\xi\rangle
=
T\dot S.
\end{equation}
Since $A=2\pi r_H$ and $\Psi=\mu\,dv$, the energy supply term is
\begin{equation}
A\langle\Psi,\xi\rangle
=
2\pi r_H\mu.
\end{equation}
Using $T=\kappa_H/(2\pi)$ together with the horizon-evolution
equation
\begin{equation}
\dot r_H
=
\frac{\kappa r_H\mu}{\kappa_H},
\end{equation}
which is equivalent to the geometric identity $A\langle\Psi,\xi\rangle=(\kappa_H/8\pi G_3)\langle\d A,\xi\rangle$ on the trapping horizon, one obtains
\begin{equation}
\dot S
=
\frac{2\pi}{4G_3}\dot r_H
=
\frac{\dot A}{4G_3}.
\end{equation}
Integration along the horizon gives
\begin{equation}
S
=
\frac{A}{4G_3}
+S_0.\label{eq:71}
\end{equation}
With the conventional choice $S_0=0$, this is the
Bekenstein-Hawking entropy. Thus, the Clausius relation determines
the variation of the entropy and recovers the area law up to an
additive constant.  The above derivation applies directly to nonextremal horizons, $\kappa_H\neq0$. The extremal entropy is obtained by continuity from the nonextremal branch; the Clausius relation alone becomes degenerate when $T=0$. Within the effective-source convention of Eq.~\eqref{eq:EMS}, the horizon condition $F(v,r_H)=0$ gives
\begin{equation}
E_{\mathrm{MS}}\big|_H
=
\frac{1}{8G_3},
\qquad
\left\langle dE_{\mathrm{MS}},\xi\right\rangle=0.
\label{eq:EMS-degenerate}
\end{equation}
The projection of the Unified First Law along the trapping horizon therefore
becomes
\begin{equation}
0
=
T\dot S+\widetilde W\dot V.
\label{eq:horizon-balance}
\end{equation}
This is a dynamical balance relation rather than an equilibrium first law; by Eq.~\eqref{eq:kappa-W} it holds identically.
The constancy of $E_{\mathrm{MS}}$ follows from the factor $r^{D-3}$ entering the generalized Misner-Sharp energy, which becomes unity in three spacetime dimensions.

Its physical interpretation nevertheless depends on the treatment of the cosmological constant. If the cosmological contribution is retained on the geometric side of the field equations, it is natural to introduce the AdS-adjusted quasilocal energy
\begin{equation}
E_{\mathrm{AdS}}
\equiv
\frac{1}{8G_3}
\left(
-F+\frac{r^2}{\ell^2}
\right)
=
\frac{1}{8G_3}
\left(
M+Qr^{1-w}
\right).
\label{eq:MS74}
\end{equation}
This normalization assigns zero energy to the massless BTZ geometry and is
consistent with the static mass convention $E=M/(8G_3)$ used below. A
normalization in which global AdS has zero energy differs from
Eq.~\eqref{eq:MS74} only by the additive constant $1/(8G_3)$ and
therefore gives the same differential balance law.
Using the matter work density $W=\rho$, direct differentiation gives
\[
dE_{\mathrm{AdS}}=A\Psi+W\,dV,
\]
or,
\[
\partial_v E_{\mathrm{AdS}}=2\pi r\mu,
\qquad
\partial_r E_{\mathrm{AdS}}=2\pi r\rho.
\]
On the trapping horizon, the condition $F(v,r_H)=0$ gives
\begin{equation}
E_{\mathrm{AdS}}\big|_H
=
\frac{r_H^2}{8G_3\ell^2},
\label{eq:EMSAdS}
\end{equation}
which varies along a dynamical trapping horizon. Projected along $\mathcal H$, the AdS-adjusted law gives the nondegenerate balance relation
\begin{equation}
\left\langle \d E_{\mathrm{AdS}},\xi\right\rangle
=T\dot S+W\dot V=\frac{r_H\dot r_H}{4G_3\ell^2},
\label{eq:AdS-balance}
\end{equation}
both sides being positive on a future-outer horizon crossed by a positive flux. Consequently, the constancy
of the unadjusted Misner-Sharp energy is a precise three-dimensional
property of the effective-source convention, but it should not be
interpreted as a convention-independent thermodynamic degeneracy.

Independently of this quasilocal-energy convention, an exact
parameter-space identity is obtained by restricting to the static family,
$\dot M=\dot Q=0$, and defining
\begin{equation}
E=\frac{M}{8G_3}.
\end{equation}
We treat $M/(8G_3)$ as the mass parameter of the static solution
family. Its identification with a finite conserved boundary energy
depends on the choice of relaxed asymptotic boundary conditions and
the associated renormalization prescription. At fixed
$\ell$ and fixed $w<1$, the horizon relation
\begin{equation}
M=\frac{r_H^2}{\ell^2}-Qr_H^{1-w}
\end{equation}
gives
\begin{equation}
dE=T\,dS+\Phi_Q\,dQ,
\qquad
\Phi_Q=-\frac{r_H^{1-w}}{8G_3},
\label{eq:static-first-law}
\end{equation}
where
\begin{equation}
T=\frac{\kappa_H}{2\pi},
\qquad
S=\frac{2\pi r_H}{4G_3}.
\end{equation}
This relation is an exact differential identity on the static
solution space. For a generic anisotropic fluid, however, $Q$ has
not been derived from a gauge symmetry, a Noether current, or a
boundary charge. It should therefore be interpreted as a hair
parameter varied within the family of static solutions, with
$\Phi_Q$ its conjugate response, rather than as a conserved charge
in the strict thermodynamic sense.
The logarithmic branch $w=1$ must be treated separately. Its horizon
condition is
\begin{equation}
M
=
\frac{r_H^2}{\ell^2}
-
Q\ln\left(\frac{r_H}{r_0}\right),
\end{equation}
and hence
\begin{equation}
dE
=
T\,dS
+
\Phi_Q^{\log}\,dQ,
\qquad
\Phi_Q^{\log}
=
-\frac{1}{8G_3}
\ln\left(\frac{r_H}{r_0}\right).
\end{equation}
When the logarithmic coefficient is related to a Maxwell charge by
$Q=\alpha q_{\mathrm e}^{\,2}$, this work term can be rewritten as
$\Phi_{\mathrm e}\,dq_{\mathrm e}$, with the normalization fixed by
the electromagnetic action \citep{Martinez2000,Cadoni2009}.

No independent thermodynamic-volume term appears in the above
identity because the cosmological constant has been held fixed.
Allowing $\Lambda$ to vary would require an extended phase-space
analysis with a term conjugate to the cosmological pressure. The
relation derived here should therefore be understood as a
fixed-$\Lambda$, fixed-$w$ identity on the static solution space. This extension is carried out in the next section.

\section{Extended phase space and Joule-Thomson expansion}
\label{sec:JT}

The identities of Sec.~\ref{sec:thermo} were derived at fixed $\Lambda$. In the extended phase-space approach \citep{Kastor2009,Kubiznak2017}, the cosmological constant is promoted to a thermodynamic pressure, the mass is reinterpreted as an enthalpy, and the conjugate thermodynamic volume enters the first law. This framework has been implemented for BTZ black holes in Ref.~\citep{Frassino2015}, and it allows one to study the Joule-Thomson (JT) expansion, an isenthalpic throttling process introduced for AdS black holes in Ref.~\citep{Okcu2017} and applied, among other settings, to black holes with momentum relaxation \citep{Cisterna2019} and to BTZ black holes \citep{Liang2021,Zarepour2021}, as well as to dilaton black holes in $2+1$ dimensions \citep{Balart2026}. For the static Kiselev-type BTZ black holes of Sec.~\ref{sec:kiselev}, thermodynamic properties have been investigated in massive gravity \citep{CuiXu2021} and within a finite cavity \citep{Rbah2026}. To our knowledge, the Joule-Thomson expansion of the anisotropic--fluid family considered here has not been systematically investigated. We stress that the JT process is a sequence of equilibrium configurations: it explores the static solution space ($\dot M=\dot Q=0$, hence $\mu=0$) at fixed $w$ and fixed hair parameter $Q$, and it does not describe the radiative evolution of Secs.~\ref{sec:horizons} and~\ref{sec:thermo}. We work in the admissible band $Q>0$, $-1<w<1$, and treat the endpoints $w=\pm1$ at the end of the section.

\subsection{Enthalpy, equation of state and Smarr relation}

With $P=-\Lambda/(8\pi G_3)=1/(8\pi G_3\ell^2)$, the horizon condition gives the enthalpy
\begin{equation}
H\equiv\frac{M}{8G_3}=\pi P\,r_H^2-\frac{Q\,r_H^{1-w}}{8G_3},
\label{eq:enthalpy}
\end{equation}
while the temperature, entropy and thermodynamic volume are
\begin{equation}
T=4G_3P\,r_H-\frac{(1-w)\,Q}{4\pi\,r_H^{w}},\qquad
S=\frac{\pi r_H}{2G_3},\qquad
V=\left(\frac{\partial H}{\partial P}\right)_{S,Q}=\pi r_H^2 .
\label{eq:TSV-ext}
\end{equation}
The thermodynamic volume coincides with the areal volume entering the Unified First Law, and the static identity~\eqref{eq:static-first-law} extends to
\begin{equation}
\d H=T\,\d S+V\,\d P+\Phi_Q\,\d Q .
\label{eq:first-law-ext}
\end{equation}
Under a rescaling of lengths at fixed $G_3$, $H$ is invariant, while $S$, $P$ and $Q$ scale with weights $1$, $-2$ and $w-1$. Euler's theorem then yields the Smarr relation
\begin{equation}
0=TS-2PV-(1-w)\,\Phi_Q\,Q ,
\label{eq:smarr}
\end{equation}
which reduces to the BTZ relation $0=TS-2PV$ for $Q=0$ \citep{Frassino2015}. Solving Eq.~\eqref{eq:TSV-ext} for the pressure gives the equation of state
\begin{equation}
P=\frac{T}{4G_3\,r_H}+\frac{(1-w)\,Q}{16\pi G_3\,r_H^{1+w}} .
\label{eq:EoS-ext}
\end{equation}
For $Q>0$ and $T>0$ it is strictly decreasing in $r_H$ at fixed $T$, so there is no $P$-$V$ criticality and no van der Waals-like phase transition, in line with the absence of critical behavior for BTZ black holes \citep{Frassino2015}. The heat capacity at constant pressure,
\begin{equation}
C_P=T\left(\frac{\partial S}{\partial T}\right)_P=\frac{\pi r_H}{2G_3}\;\frac{T}{T+(1-w^2)\,Q\,r_H^{-w}/(4\pi)} ,
\label{eq:CP}
\end{equation}
is positive on every future-outer horizon ($T>0$) of the band, so the configurations relevant below are locally stable at fixed pressure.

\subsection{Joule-Thomson coefficient and inversion curve}

The JT coefficient, not to be confused with the null flux $\mu$, is
\begin{equation}
\mu_{\rm JT}\equiv\left(\frac{\partial T}{\partial P}\right)_H=\frac{1}{C_P}\left[T\left(\frac{\partial V}{\partial T}\right)_P-V\right].
\label{eq:muJT-def}
\end{equation}
Since the pressure decreases during the expansion, $\mu_{\rm JT}>0$ signals cooling and $\mu_{\rm JT}<0$ heating. Using Eqs.~\eqref{eq:enthalpy} and~\eqref{eq:TSV-ext}, one finds the compact expression
\begin{equation}
\mu_{\rm JT}=\frac{G_3}{\pi T}\left[\frac{r_H^2}{\ell^2}-\frac{(1-w)(2+w)}{2}\,Q\,r_H^{1-w}\right]
=\frac{G_3}{\pi T}\left[M+\frac{w(1+w)}{2}\,Q\,r_H^{1-w}\right].
\label{eq:muJT}
\end{equation}
For $Q=0$ it reduces to $\mu_{\rm JT}=2G_3r_H>0$: the BTZ black hole always cools and has no inversion point. For $Q>0$, the inversion condition $\mu_{\rm JT}=0$ selects the unique positive radius
\begin{equation}
r_i^{\,1+w}=\frac{(1-w)(2+w)\,Q}{16\pi G_3\,P_i},
\label{eq:ri}
\end{equation}
and the inversion temperature
\begin{equation}
T_i=\frac{4(1+w)G_3}{2+w}\,P_i\,r_i
=\frac{4(1+w)G_3}{2+w}\left[\frac{(1-w)(2+w)\,Q}{16\pi G_3}\right]^{\frac{1}{1+w}}P_i^{\frac{w}{1+w}} ,
\label{eq:Ti}
\end{equation}
which is positive, so that inversion always takes place on a future-outer horizon. Two features of Eqs.~\eqref{eq:muJT}-\eqref{eq:Ti} are worth noting.

\begin{figure}[t]
\centering
\includegraphics[width=0.8\linewidth]{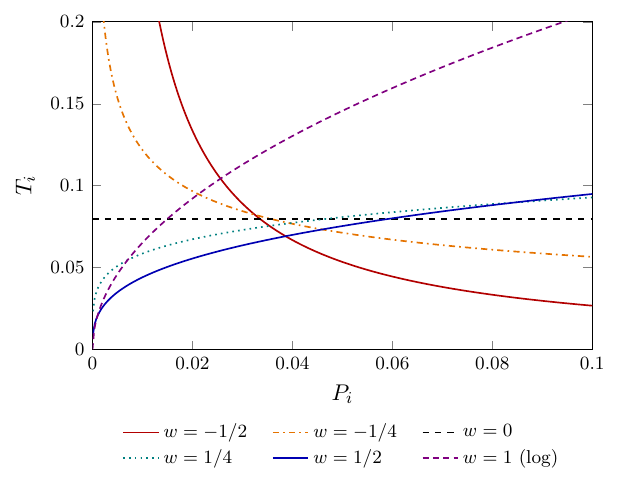}
\caption{Inversion curves $T_i(P_i)$, Eq.~\eqref{eq:Ti}, for several values of $w$, in units $G_3=Q=1$; the $w=1$ curve is Eq.~\eqref{eq:Ti-log}. The cooling region ($\mu_{\rm JT}>0$) lies above each curve and the heating region below it.}
\label{fig:inversion}
\end{figure}

\begin{enumerate}[label=(\roman*)]
\item The inversion curve is a power law with exponent $w/(1+w)$ (Fig.~\ref{fig:inversion}). For $w>0$, $T_i$ grows with $P_i$ and vanishes as $P_i\to0$, so there is no nonzero minimum inversion temperature, as for the planar black holes of Ref.~\citep{Cisterna2019}. For $w=0$ the inversion temperature is constant, $T_i=Q/(4\pi)$, and for $w<0$ it decreases with $P_i$ and diverges as $P_i\to0$.
\item The mass at the inversion point is $M_i=-\tfrac12w(1+w)Q\,r_i^{1-w}$. For $w>0$ inversion therefore occurs on isenthalps with $M_{\rm ext}<M<0$, i.e., on the outer horizon of the two-horizon (Reissner-Nordstr\"om-like) regime of Table~\ref{tab:roots}, whereas for $w<0$ it occurs at $M>0$. Equation~\eqref{eq:muJT} shows that isenthalps with $Mw\ge0$ never cross the inversion curve: for $w>0$ (resp.\ $w<0$) they cool (resp.\ heat) all the way.
\end{enumerate}

\subsection{Isenthalpic curves}

\begin{figure}[t]
\centering
\includegraphics[width=1\linewidth]{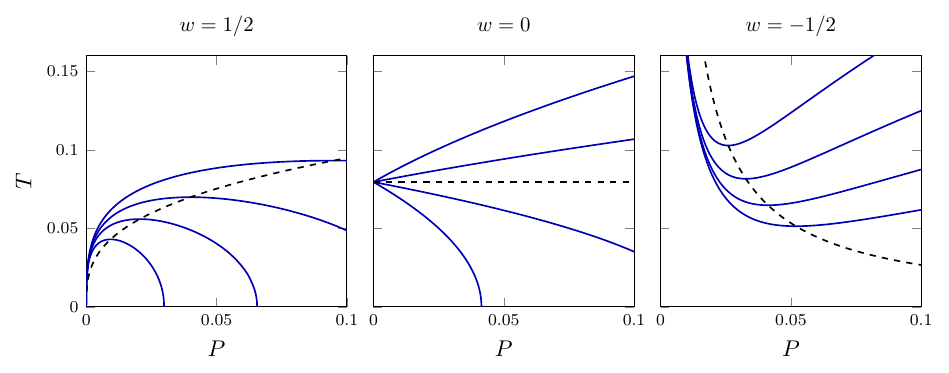}
\caption{Isenthalpic curves, Eq.~\eqref{eq:isenthalps} (solid), and inversion curves (dashed), in units $G_3=Q=1$. Left, $w=1/2$: from bottom to top $H=-0.065,-0.05,-0.04,-0.03$; each isenthalp reaches its maximum on the inversion curve. Center, $w=0$: from bottom to top $H=-0.03,-0.01,0.01,0.03$; the inversion line $T=Q/(4\pi)$ is the isenthalp $H=0$ and is never crossed. Right, $w=-1/2$: from bottom to top $H=0.01,0.02,0.04,0.08$; each isenthalp reaches its minimum on the inversion curve.}
\label{fig:isenthalps}
\end{figure}

At fixed $H$, the isenthalpic curves are parametrized by the horizon radius,
\begin{equation}
P=\frac{H}{\pi r_H^2}+\frac{Q}{8\pi G_3\,r_H^{1+w}},\qquad
T=\frac{4G_3H}{\pi r_H}+\frac{(1+w)\,Q}{4\pi\,r_H^{w}} .
\label{eq:isenthalps}
\end{equation}
Since $V\d P=-T\d S$ along an isenthalp, the pressure decreases monotonically as $r_H$ grows on the physical branch $T>0$, so the expansion corresponds to increasing $r_H$. The derivative $\d T/\d r_H$ vanishes exactly at the inversion point, where
\begin{equation}
\frac{\d^2T}{\d r_H^2}\bigg|_{i}=-\frac{w(1-w^2)\,Q}{4\pi\,r_i^{2+w}} .
\label{eq:d2T}
\end{equation}
Hence the inversion point is a maximum of the isenthalpic curve for $w>0$ and a minimum for $w<0$ (Fig.~\ref{fig:isenthalps}). In both cases the cooling region ($\mu_{\rm JT}>0$) lies above the inversion curve in the $T$-$P$ plane and the heating region below it, but the order in which an expanding black hole visits them is reversed. For $w>0$ (positive tangential pressure) one recovers the behavior found for charged AdS black holes \citep{Okcu2017}: the high-pressure part of the isenthalp lies in the heating region and the black hole cools after crossing the inversion curve. For $w<0$ (tangential tension) the black hole first cools, reaches a minimum temperature on the inversion curve and then heats up as the pressure keeps decreasing. This is the behavior reported in Ref.~\citep{Cisterna2019} for neutral planar black holes of massive gravity; here it arises in Einstein gravity with matter satisfying the DEC, and it is controlled solely by the sign of $p_\perp$. Isenthalpic minima have also been reported for four-dimensional AdS black holes surrounded by quintessence \citep{Gogoi2026}. There the Kiselev fluid with $-1<w_q<-1/3$ has negative tangential pressure, $p_t=\tfrac12(1+3w_q)\rho$, in line with the present criterion. In four dimensions, however, the mass and curvature terms of the metric function are also $r$-dependent and compete with the hair, so the sign of $p_t$ alone need not decide the character of the inversion point. In $2+1$ dimensions the mass term is independent of $r$, and this is why the criterion becomes exact.

The dust branch $w=0$ separates the two behaviors. In this case $\mu_{\rm JT}=G_3M/(\pi T)$, so the sign of $\mu_{\rm JT}$ is the sign of $M$, and the inversion line $T=Q/(4\pi)$ coincides with the isenthalp $M=0$. No isenthalp crosses it: those with $M>0$ cool monotonically and approach $T=Q/(4\pi)$ from above as $P\to0$, while those with $M<0$ heat monotonically and approach it from below.

\subsection{The endpoints \texorpdfstring{$w=1$}{w=1} and \texorpdfstring{$w=-1$}{w=-1}}

For the logarithmic branch we keep the reference scale $r_0$ fixed and independent of $\ell$. Then $H=\pi Pr_H^2-Q\ln(r_H/r_0)/(8G_3)$, $T=4G_3Pr_H-Q/(4\pi r_H)$, $V=\pi r_H^2$, and
\begin{equation}
\mu_{\rm JT}=\frac{G_3}{\pi T}\left[\frac{r_H^2}{\ell^2}-\frac{3}{2}\,Q\right],\qquad
r_i^2=\frac{3Q}{16\pi G_3P_i},\qquad
T_i=2\sqrt{\frac{G_3\,Q\,P_i}{3\pi}} ,
\label{eq:Ti-log}
\end{equation}
independently of $r_0$. These expressions follow from Eqs.~\eqref{eq:muJT}-\eqref{eq:Ti} through the confluent limit of Sec.~\ref{sec:branches}, $(1-w)Q_{\rm gen}\to Q$ as $w\to1$, and the inversion point is again a maximum of the isenthalps. Since $H$ now depends on $r_0$, the Smarr relation acquires the term $r_0\,\partial H/\partial r_0=Q/(8G_3)$, i.e., $0=TS-2PV+Q/(8G_3)$. The scaling $T_i\propto\sqrt{P_i}$ agrees, after matching the normalization of $Q$ to the Maxwell charge, with the inversion temperature found for the charged BTZ black hole when the logarithmic scale is treated as independent of $\ell$; if the scale is instead tied to the AdS radius, the thermodynamic volume changes and no inversion arises \citep{Zarepour2021}.

For the cosmological branch $w=-1$, $H=\pi P_{\rm eff}\,r_H^2$ and $T=4G_3P_{\rm eff}\,r_H$, with $P_{\rm eff}=P-Q/(8\pi G_3)=1/(8\pi G_3\ell_{\rm eff}^2)$. The system is a BTZ black hole at the shifted pressure, $\mu_{\rm JT}=2G_3r_H>0$, and there is no inversion, in agreement with the interpretation of $w=-1$ as a renormalization of the AdS radius.

\section{Discussion and concluding remarks}
\label{sec:conclusions}

We have obtained, in closed form, the general circularly symmetric, radiating $(2+1)$-dimensional black-hole solution of the ansatz~\eqref{eq:metric} sourced by a Type~II anisotropic null fluid with tangential equation of state $p_\perp=w\rho$, Eqs.~\eqref{eq:Fsol} and~\eqref{eq:27}, and developed its causal structure, its Kodama-Hayward thermodynamics and the extended thermodynamics of its static sector. The main results are the following.
At the level of exact solutions, the generic power-law family
reproduces Husain's linear null-fluid solution under the identification $w=k$. The new result is the completion of the resonant sector $w=k=1$, where the two independent radial modes of the homogeneous equation coalesce and the missing second solution becomes logarithmic. This clarifies, through the indicial structure of the master equation, how
the usual power-law parametrization must be supplemented at $k=1$. Although $w=1$ and $w=-1$ coincide with the two endpoints of the dominant-energy interval, their mathematical roles are different. At $w=1$ the homogeneous radial equation has a double root, producing a genuinely new logarithmic solution. This branch has the same radial dependence and algebraic stress-tensor structure as the charged BTZ solution and, in the static Maxwell realization, reproduces the charged BTZ geometry after the appropriate normalization of $Q$. It therefore provides a broader interpretation of the $k=1$ Husain sector,
which need not be sourceless when the logarithmic branch is included. In the static limit the family coincides with the three-dimensional Kiselev-type BTZ black hole under $w=1+2w_q$, Eq.~\eqref{eq:kiselev}; the radiating completion and the logarithmic resonance are absent from that description, whose $w_q\to0$ limit corresponds to the naive substitution $w=1$.
By contrast, $w=-1$ is not a resonant value of the homogeneous equation. It is a regular member of the generic power-law family for which the matter term scales as $r^2$ and becomes indistinguishable from the cosmological contribution at the level of the metric function. For constant $Q$, its effect is simply to renormalize the effective AdS radius. Thus, the logarithmic resonance at $w=1$ and the cosmological degeneracy at $w=-1$
are physically related to the boundaries of the causal matter interval but are not the same mathematical phenomenon. For $-1<w\leq1$, the curvature invariants approach their AdS$_3$ values at large radius. The corresponding metric corrections, however, violate the standard Brown-Henneaux falloff conditions and require relaxed boundary conditions for the definition of finite asymptotic charges. The endpoint $w=-1$ instead changes the leading curvature scale and remains asymptotically AdS only when $0\leq Q<\ell^{-2}$.

On causal structure, we have established a self-contained set of local admissibility conditions combining the energy conditions, curvature regularity, and the existence of positive marginal roots, and used it to produce the complete root inventory of the family, Table~\ref{tab:roots}, as a function of $(w,M,Q)$: single future-outer horizons, Reissner-Nordstr\"om-like inner/outer trapping horizons, an extremal locus $M_{\rm ext}(w,Q)<0$, and a regime with no positive trapping-horizon root. The possible interpretation of the inner root as a Cauchy horizon requires a global extension and stability analysis beyond the scope of the present work. Whether the regime with no positive root corresponds to a globally naked singularity depends on the complete causal evolution and lies beyond the local trapping-horizon analysis performed here. This also allows us to correct a regularity claim in the literature for the dust branch $w=0$, which is curvature-singular at $r=0$ rather than regular there. Moreover, for the same Type~II source, the dominant energy condition admits the negative-pressure interval $-1\le w<0$, which is excluded by the more restrictive condition $P\ge0$ used in Ref.~\citep{Husain1995}.

On the thermodynamic side, we have shown that the Kodama-Hayward formalism applies consistently to this anisotropic family. The horizon temperature, the Unified First Law, and the Bekenstein-Hawking entropy follow from the local geometric and matter
variables, with the entropy variation obtained by matching the energy-supply term to the Clausius relation along a nonextremal trapping horizon. We have also distinguished two distinct conventions for the quasilocal energy. If the cosmological constant is treated as an effective source, the unadjusted
Misner-Sharp energy is constant on the trapping horizon and its projected Unified First Law becomes the dynamical balance relation
\eqref{eq:horizon-balance}, which holds identically because in $2+1$ dimensions the surface gravity is fixed by the local work density, Eq.~\eqref{eq:kappa-W}. If the cosmological contribution is instead kept on the geometric side, the AdS-adjusted quasilocal energy varies with the horizon radius according
to Eq.~\eqref{eq:EMSAdS}, and its projection gives the nondegenerate balance law~\eqref{eq:AdS-balance}. Thus, the
horizon constancy of the unadjusted energy is a three-dimensional property of a particular, explicitly stated convention, rather than a universal thermodynamic degeneracy.

For the static family at fixed $\Lambda$ and fixed $w$, the horizon equation yields the exact solution-space identity
\eqref{eq:static-first-law}. The parameter $Q$ has not been derived from a gauge symmetry, a Noether current, or an asymptotic conserved charge for generic $w$, and should therefore be interpreted as anisotropic hair, with $\Phi_Q$ its conjugate response. Only when an underlying matter theory provides the corresponding conserved quantity, as in the Maxwell branch, can
this pair be assigned the usual charge-potential interpretation. No
independent pressure-volume term occurs here because the cosmological constant is held fixed.

Allowing $\Lambda$ to vary, the static family acquires a consistent extended first law and Smarr relation, a monotonic equation of state without $P$-$V$ criticality, and a positive heat capacity $C_P$ on every future-outer horizon. Its Joule-Thomson expansion is fully analytic: the inversion temperature scales as $T_i\propto Q^{1/(1+w)}P_i^{w/(1+w)}$, and the sign of the tangential pressure decides whether the inversion point is a maximum ($w>0$, as for charged AdS black holes) or a minimum ($w<0$, the anomalous behavior reported case by case in massive gravity and in four-dimensional quintessence backgrounds, for which the present analysis provides a simple explanation in $2+1$ dimensions) of the isenthalpic curves, with the dust branch $w=0$ as the marginal case in which the inversion line is itself an isenthalp. The logarithmic branch reproduces the charged BTZ result, and the cosmological branch $w=-1$ shows no inversion. To our knowledge, the Joule-Thomson expansion of the Kiselev-type BTZ family had not been analyzed before.

Taken together, these results place the vacuum BTZ black hole, the charged (Maxwell) BTZ black hole, the pressureless dust branch, the cosmological (AdS-renormalizing) branch and the generic anisotropic hair within a single exact and thermodynamically consistent family, governed by one equation of state parameter $w$ and one hair function $Q(v)$.

Several extensions are left for future work: the heat capacity $C_Q=T(\partial S/\partial T)_Q$ in the fixed-$\Lambda$ ensemble and its sign changes across the family, the associated free energies and global thermodynamic stability, including possible Hawking-Page-like transitions, and the dependence of these results on the choice of ensemble. A further direction is the extension of the present construction to rotating generalizations of the anisotropic hair, and to the inclusion of back-reaction from the emitted radiation on the asymptotic region.

\section*{Acknowledgments}
J.S. acknowledges the hospitality of the Facultad de F\'isica at the Universidad Veracruzana, where this work was initiated. C.C. is grateful to the Instituto de Física of the Pontificia Universidad Católica de Valparaíso, especially to J.S. and R.H., for their hospitality. G.A.P., C.C. and M.C. work was partially supported by S.N.I.I. (SECIHTI-M\'exico). G.A.P. was supported by SECIHTI through the {\it Estancias Posdoctorales por México 2023(1)} program.

\subsection*{AI USE DISCLOSURE}

The authors used Claude (Opus 5.5, Anthropic) to independently verify the symbolic derivations. All results were reviewed and checked by the authors, who take full responsibility for the content of this manuscript.

\bibliographystyle{unsrt}

\end{document}